\documentclass[10pt]{amsart}
\usepackage[numbers,sort&compress]{natbib}
\usepackage{microtype}
\usepackage{amsfonts}
\usepackage{amssymb}
\usepackage{amsmath,amsthm}

\usepackage[colorlinks,linkcolor=blue,citecolor=blue,urlcolor=blue]{hyperref}

\newcommand{\beq}{\begin{equation}}
\newcommand{\eeq}{\end{equation}}
\newcommand\noi{\noindent}
\newcommand{\tbf}{\textbf}

\theoremstyle{plain}
\newtheorem{theorem}{Theorem}

\newtheorem{proposition}[theorem]{Proposition}

\theoremstyle{definition}
\newtheorem{definition}[theorem]{Definition}
\theoremstyle{remark}
\newtheorem{remark}[theorem]{Remark}

\begin{document}

\title[A Group Entropy for Factorially Growing Systems]{A Group Entropy for Factorially Growing Systems via the Inverse of the Gamma Function}

\author{Piergiulio Tempesta}
\address{Departamento de F\'{\i}sica Te\'{o}rica, Facultad de Ciencias F\'{\i}sicas, Universidad Complutense de Madrid, Plaza de Ciencias~1, 28040 Madrid, Spain}
\address{Instituto de Ciencias Matem\'aticas (ICMAT), C/ Nicol\'as Cabrera 13--15, 28049 Madrid, Spain}
\email{p.tempesta@fis.ucm.es, piergiulio.tempesta@icmat.es}



\date{December 9, 2026}

\begin{abstract}
We introduce a two-parameter entropy, generalizing the R\'enyi and Shannon entropies, which is defined in terms of the principal inverse of the Euler Gamma function. It is designed for systems whose state space grows factorially with the number $N$ of constituents, as in the analysis of ordinal patterns of noisy time series. For such systems the Shannon and R\'enyi entropies do not satisfy the extensivity requirement: on the uniform distribution they grow as $N\ln N$. The new entropy, instead, is linear in $N$, up to an additive constant. It is derived within the theory of group entropies and is composable: the composition rule for two independent systems is governed by a formal group law, written explicitly in terms of the Gamma function; interestingly, its coefficients involve the values of the Riemann zeta function at the integers. A topological version of the entropy is also introduced for ordinal patterns.
\end{abstract}

\maketitle

\tableofcontents

\section{Introduction}

The study of classical and quantum information measures has attracted significant attention in the last decades. In particular, the theory of generalized entropies has been a source of new information-theoretical tools for studying complex systems.

In order to describe the statistical properties of a complex system, a crucial aspect is to determine the way its state space grows by adding new constituents (for instance, particles) to the system. This is mathematically described in terms of the state space growth rate function $\mathcal{W}=\mathcal{W}(N)$, which gives the number of states accessible to a system with $N$ constituents. In particular, when $\mathcal{W}(N)= N^{\rho}$ or $\mathcal{W}(N)= k^{N}$, with $k>1$, we shall say that the system grows polynomially or exponentially, respectively.
We shall say that each function $\mathcal{W}(N)$ selects a \textit{universality class of systems}, sharing the same growth rate of the corresponding state space \cite{TJ2020SR}.

More recently, systems exhibiting a super-exponential growth have attracted considerable attention. A fundamental source of examples of dynamics of this kind is provided by the study of ordinal patterns in time series analysis \cite{A2010BOOK}.

The notion of permutation entropy, introduced by Bandt and Pompe in \cite{Bandt2002}, has been successfully applied to many contexts, ranging from physics to biology, medical applications and economics \cite{A2010BOOK,Bandt2019,Zanin2012}.

In this approach, a real-valued time series is encoded through the order relations among $L$ consecutive values: each window is replaced by the permutation that sorts it, its \textit{ordinal pattern}, and permutation entropy is the Shannon entropy of the resulting distribution of patterns. No partition of the state space has to be chosen, and for deterministic dynamics generated by piecewise monotone interval maps, the entropy per symbol tends to the Kolmogorov--Sinai entropy as $L$ grows \cite{Bandt2002B}. For noisy or random signals, however, all the $L!$ patterns are allowed: their number grows super-exponentially with $L$, and the entropy per symbol diverges.

The study of new information measures for super-exponentially growing systems has been initiated in \cite{JPPT2018JPA,PT2020CHA}. In particular, in \cite{PT2020CHA} a new entropy has been proposed (the stretched-exponential entropy), which has recently been applied to the study of cosmological data \cite{TJ2025PLA} and of black hole thermodynamics \cite{JJT2026ROPP}.

In Refs. \cite{ADT2021CHA,ADT2022CNS,ADT2022CHA}, a new approach to the theory of permutation entropy has been proposed, which allows one to obtain information measures that remain finite in super-exponential regimes.
In the same vein, in this article we introduce a new information measure, which generalizes the R\'enyi \cite{Renyi1960} and Shannon \cite{Shannon1948} entropies and is adapted to systems whose state space follows a \textit{factorial growth law}, ${\mathcal{W}(N)=(N!)^{\gamma}}$, $\gamma>0$ (see Remark \ref{rem:gamma} for the role of the parameter $\gamma$). We shall refer to this universality class as the \textit{factorial class}. Formally, this measure belongs to the class of \textit{group entropies}, which are information measures derived by means of a group-theoretical framework. This notion has been proposed in \cite{PT2011PRE} and developed in a series of papers, among them Refs. \cite{PT2016AOP,PT2016PRA,ET2017JSTAT,JPPT2018JPA,JT2019ENT,RRT2019PRA,TJ2020SR,GPB2020PHA,PT2020CHA,HPPP2022ENT}.

A natural criterion for selecting an information measure adapted to a given universality class is the \textit{extensivity requirement} of \cite{TJ2020SR}: on the uniform distribution, which represents the most disordered state of an isolated system, the measure should grow proportionally to the number $N$ of constituents.

We shall state this requirement in two forms. In the strict form, an information measure $S$ evaluated on the uniform distribution over $W:=[\mathcal{W}(N)]$ states, where $[x]$ denotes the integer part of $x$, must be a linear function of $N$, up to an additive constant. In the asymptotic form, appropriate for large systems, one only asks that
\beq \label{eq:ext}
\lim_{N\to \infty}\frac{S\big(\frac{1}{W},\ldots,\frac{1}{W}\big)}{N}=\ell, \qquad \ell>0.
\eeq
The theory of group entropies allows one to construct, for each universality class of complex systems, defined by a specific growth rate $\mathcal{W}(N)$ of the state space, an information measure with several relevant properties: on the uniform distribution it grows linearly in $N$, it is composable, and it satisfies the first three Shannon--Khinchin axioms \cite{TJ2020SR} (see Theorem \ref{theo1} below). Moreover, it is compatible with the Shore--Johnson axioms of statistical inference, in the sense of \cite{JK2019PRL} (see Remark \ref{rem:SJ}).
Our setting is purely information-theoretical, and thermodynamics is not discussed here; nevertheless, a thermodynamic interpretation of the entropy proposed in this paper is possible by means of the theory developed in \cite{JJT2026ROPP} for group entropies.

In the exponential class $\mathcal{W}(N)=k^{N}$, the Shannon and R\'enyi entropies are extensive in the strict sense of the definition above: on the uniform distribution they grow proportionally to $N$. In the factorial class this is no longer true: they are equal to $\gamma\ln N!\sim\gamma N\ln N$, so that their value per constituent diverges logarithmically. This is precisely the divergence of the permutation entropy per symbol mentioned above, and it is the main motivation for the present work. In fact, the entropy introduced in this paper takes, on the same distribution, a value proportional to $N-1$: it plays for the factorial class the role that the Shannon entropy plays for the exponential one.

More generally, for the Shannon and R\'enyi entropies, both equal to $\ln W$ on the uniform distribution, Fekete's lemma \cite{Fekete1923} ensures that, whenever the growth function is supermultiplicative, namely $\mathcal{W}(N+M)\geq \mathcal{W}(N)\,\mathcal{W}(M)$, the limit in \eqref{eq:ext} exists and coincides with $\sup_{N}\,\ln \mathcal{W}(N)/N$; hence, it is finite if and only if $\mathcal{W}(N)$ grows at most exponentially. The factorial class is supermultiplicative, since $(N+M)!=\binom{N+M}{N}\,N!\,M!$, but it grows faster than any exponential: therefore, the limit is infinite.
A fortiori, the same holds for the Tsallis entropy $S_q$ \cite{Tsallis2009} with $0<q<1$, which on the uniform distribution is not smaller than $\ln W$. In the case $q>1$, $S_q$ is bounded and the limit in \eqref{eq:ext} vanishes.

In \cite{JPPT2018JPA}, an entropy suitable for the super-exponential universality class of systems characterized by the growth law $\mathcal{W}(N)= N^{\gamma N}$ has been proposed. By Stirling's formula, this entropy also satisfies the asymptotic condition \eqref{eq:ext} on the factorial class, and has been used in the theory of permutation entropy \cite{ADT2021CHA}. It is important to notice that, as we shall prove, on the factorial class its relative deviation from the limiting value decays as $1/\ln N$ only, whereas the entropy introduced here satisfies the extensivity requirement in its strict form. Precisely, we propose the following

\begin{definition} \label{def:main} Let $p=(p_1,\ldots,p_W)$, $W\geq 1$, with $p_i\geq 0$, and $\sum_{i=1}^{W}p_i=1$, be a discrete probability distribution. We introduce the entropy
\beq \label{FE}
Z_{\alpha,\gamma}(p_1,\ldots,p_{W})= \frac{\gamma}{(\Gamma^{-1})'(1)}\left(\Gamma^{-1}\left(\exp\bigg({\frac{\ln \sum_{i=1}^{W}p_i^{\alpha}}{\gamma(1-\alpha)}}\bigg)\right)- \Gamma^{-1}(1) \right)\ ,
\eeq
where $0 < \alpha\leq 1$ and $\gamma>0$; for $\alpha=1$, the limit $\alpha\to 1$ is understood.
\end{definition}
\noi Here $W$ denotes the number of states of a probability distribution, whereas $\mathcal{W}$ is the growth function; we recall that for a system with $N$ constituents, $W=[\mathcal{W}(N)]$, where $[\cdot]$ denotes the integer part function. Moreover, $\Gamma^{-1}(x)$ represents the \textit{principal inverse Gamma function} (see Section \ref{sec:31}). Since $\Gamma^{-1}(1)=2$ and $(\Gamma^{-1})'(1)=1/\Gamma'(2)$, entropy \eqref{FE} can be written in the equivalent form

\beq \label{eq:FEcompact}
Z_{\alpha,\gamma}(p)= \lambda \left[\Gamma^{-1}\Big(e^{R_{\alpha}(p)/\gamma}\Big)-2\right], \qquad \lambda:=\gamma\,\Gamma'(2),
\eeq
where $R_{\alpha}(p)$ denotes the classical R\'enyi entropy,
\[
R_{\alpha}(p):= \frac{1}{1-\alpha}\ln \Big(\sum_{i=1}^{W}p_i^{\alpha}\Big), \qquad R_{1}(p):=\lim_{\alpha\to 1}R_{\alpha}(p)=\sum_{i=1}^{W}p_i\ln \frac{1}{p_i}.
\]

Our main result can be stated as follows.
\begin{theorem} \label{thm:main}
Let $0<\alpha\leq 1$ and $\gamma>0$. The entropy $Z_{\alpha,\gamma}$ \eqref{FE} has the following properties.
\begin{enumerate}
\item[(i)] It is a group entropy: it satisfies the Shannon--Khinchin axioms (SK1)-(SK3) and is strictly composable, with composition law
\[
\Phi(x,y)= \lambda \left\{\Gamma^{-1}\Big[\Gamma\Big(\frac{x}{\lambda}+2\Big)\, \Gamma\Big(\frac{y}{\lambda}+2\Big)\Big] -2\right\},
\]
whose Taylor series at the origin is a commutative formal group law over $\mathbb{R}$.
\item[(ii)] It is concave.
\item[(iii)] It satisfies the extensivity requirement in its strict form on the factorial class $\mathcal{W}(N)=(N!)^{\gamma}$: on the uniform distribution over $W$ states, $Z_{\alpha,\gamma}=\lambda\,(N-1)$, exactly if $(N!)^{\gamma}$ is an integer and up to a correction $O(1/W)$ otherwise.
\item[(iv)] For every distribution $p$, $\lim_{\gamma\to\infty}Z_{\alpha,\gamma}(p)=R_{\alpha}(p)$.
\end{enumerate}
\end{theorem}
The notions of group entropy and of formal group law are recalled in Section \ref{sec:2}. Theorem \ref{thm:main} collects the results proved in Sections \ref{sec:3} and \ref{sec:5}: statement (i) follows from Remark \ref{rem:wp} and Propositions \ref{prop:comp} and \ref{prop:fgl}, statement (ii) is Proposition \ref{prop:conc}, statement (iii) is Proposition \ref{prop:ext}, together with Remark \ref{rem:intpart}, and statement (iv) is Proposition \ref{prop:limit}.

\vspace{2mm}

In the following, we shall discuss the derivation of entropy \eqref{FE} from a group-theoretical analysis and its main properties. In Section \ref{sec:34}, we compare it with the entropy of Ref. \cite{JPPT2018JPA} and discuss the case of ordinal patterns, for which a topological version of the entropy is introduced. Although the purpose of this paper is of a theoretical nature, we believe that this entropy can be useful in all contexts of statistical mechanics and data analysis where a factorial growth of the space of allowed states emerges, since it provides an information measure strictly extensive in this factorial regime, whose value per constituent converges to the limit \eqref{eq:ext} much faster than that of the entropy of Ref. \cite{JPPT2018JPA} (see Section \ref{sec:rate}).

\section{Group entropy theory: a short overview}

\label{sec:2}

Many entropic functionals other than Shannon's have been put forward over the years, with applications in physics, in the social and economic sciences, and in classical and quantum information theory. Group entropies provide a common framework for a wide family of them: many known entropies can be classified within it, and new ones can be designed for a prescribed purpose. In this section, we recall the definitions and results needed in the sequel, referring to \cite{ADT2022CHA} for a more detailed account.

\subsection{The composability axiom}

\label{sec:21}

Throughout, $\mathcal{P}$ denotes the set of discrete probability distributions $p=(p_{1},\ldots ,p_{W})$, $W\geq 1$, and $S$ is a function on $\mathcal{P}$ with non-negative values. We recall the first three axioms of Shannon and Khinchin \cite{Shannon1948,Khinchin}, hereafter (SK1)-(SK3):

\noindent \textbf{(SK1)} \textit{Continuity}: $S$ depends continuously on $p_{1},\ldots ,p_{W}$. \newline
\noindent \textbf{(SK2)} \textit{Maximality}: for every $W$, the uniform distribution maximizes $S$. \newline
\noindent \textbf{(SK3)} \textit{Expansibility}: $S(p_{1},\ldots ,p_{W},0)=S(p_{1},\ldots ,p_{W})$.

\begin{definition}
By a \textit{generalized entropy} we mean any function $S: \mathcal{P} \to \mathbb{R}_{\geq 0}$ for which (SK1)-(SK3) hold.
\end{definition}

These three axioms alone do not single out functionals that are meaningful in information theory and statistics: one also needs a rule for combining independent systems. This is the content of the \textit{composability axiom}, a notion which goes back to \cite{Tsallis2009} and was formulated axiomatically in~\cite{PT2016AOP,PT2016PRA,TJ2020SR}.

\begin{definition}[Composability Axiom \cite{PT2016AOP}]
\label{composab} A generalized entropy $S$ is said to be \textit{strictly composable} (or composable tout court) if a continuous function $\Phi (x,y)$ of two real variables, the \textit{composition law}, exists with the following properties:

\begin{description}
\item[(C1)] Composability: $S(p\times q)=\Phi (S(p),S(q))$ for all $p,q\in
\mathcal{P}$;

\item[(C2)] Symmetry: $\Phi (x,y)=\Phi (y,x)$;

\item[(C3)] Associativity: $\Phi (x,\Phi (y,z))=\Phi (\Phi (x,y),z)$;

\item[(C4)] Null-composability: $\Phi (x,0)=x$.
\end{description}
\end{definition}

Here $p\times q$ denotes the product distribution $(p_{i}q_{j})$, which describes two statistically independent systems. If (C1) is only assumed when $p$ and $q$ are both uniform, one speaks of a \textit{weakly composable} entropy \cite{PT2016AOP}.

\begin{definition}[\cite{PT2016AOP,PT2016PRA}]
\label{def:groupentropy} A \textit{group entropy} is a function $S:\mathcal{P}\rightarrow \mathbb{R}_{\geq 0}$ which satisfies the Shannon--Khinchin
axioms (SK1)-(SK3) and the composability axiom (C1)-(C4).
\end{definition}

The admissible composition laws $\Phi(x,y)$ are characterized by the theory of formal groups \cite{Haze}, a classical tool of algebraic topology and number theory.

\subsection{Formal group laws}

\label{sec:22}

\begin{definition} \label{def:fgl}
Let $R$ be a commutative ring with identity and let $R[[x_{1},x_{2},\ldots]]$ denote the ring of formal power series in $x_{1},x_{2},\ldots$ over $R$. A \textit{one-dimensional formal group law} over $R$ is a series $\Phi (x,y)=x+y+\ldots\in R[[x,y]]$ which satisfies the following conditions:
\begin{enumerate}
\item[(i)] $\Phi (x,0)=\Phi (0,x)=x$;
\item[(ii)] $\Phi (\Phi (x,y),z)=\Phi (x,\Phi (y,z))$.
\end{enumerate}
It is called \textit{commutative} if, in addition, $\Phi (x,y)=\Phi (y,x)$.
\end{definition}

The name is justified by the existence, for every formal group law, of a formal inverse: a series $\varphi (x)\in R[[x]]$ with $\Phi (x,\varphi (x))=0$. We refer to \cite{Haze} for a comprehensive treatment of the theory and to~\cite{Serre1992} for a concise one.

The simplest examples are the \textit{additive} law $\Phi (x,y)=x+y$ and the \textit{multiplicative} law $\Phi (x,y)=x+y+axy$, $a\in \mathbb{R}$. Two further classical instances are the \textit{hyperbolic} law $\Phi (x,y)=(x+y)/(1+xy)$, i.e. the relativistic composition of velocities, and the \textit{Euler} law $\Phi (x,y)=(x\sqrt{1-y^{4}}+y\sqrt{1-x^{4}})/(1+x^{2}y^{2})$, which arises from Euler's addition theorem for elliptic integrals.

If $R$ contains $\mathbb{Q}$, every commutative one-dimensional formal group law over $R$ can be written as
\beq \label{eq:phi}
\Phi(x,y)=G(G^{-1}(x)+G^{-1}(y))
\eeq
for a suitable formal power series $G(t)=t+O(t^{2})$. This classical result is the bridge between formal group theory and group entropies.

\subsection{\texorpdfstring{Group logarithms and $Z$-entropies}{Group logarithms and Z-entropies}}

\label{sec:23}

Let $G$ be a real function which is strictly increasing and tangent to the identity at the origin, namely $G(t)=t+O(t^{2})$ as $t\rightarrow 0$; in particular, $G(0)=0$. The associated \textit{group logarithm} is $\log _{G}(x):=G(\ln x)$, and $G$ is required to be such that $\log _{G}$ is concave; conditions ensuring this are given in \cite{PT2016PRA}. The inverse function, $\exp _{G}(x)=e^{G^{-1}(x)}$, is the corresponding \textit{group exponential}.

The best known nontrivial example is the $q$-logarithm of nonextensive statistical mechanics \cite{Tsallis2009}, obtained for
\begin{equation}
G(t)=\frac{e^{(1-q)t}-1}{1-q},\qquad \log _{q}(x)=G(\ln x)=\frac{%
x^{1-q}-1}{1-q},\qquad q>0\,.  \label{qlog}
\end{equation}%

Group logarithms are the building blocks of group entropies, since they convert the additivity of the ordinary logarithm into a formal group law: indeed,
\[
\log _{G}(xy)=\chi \big(\log _{G}x,\log _{G}y\big),
\]
where $\chi$ is the group law \eqref{eq:phi} associated with $G$. In particular, they define the $Z$-entropies of~\cite{PT2016PRA}: for $\alpha >0$ and a group logarithm $\log _{G}$,
\begin{equation} \label{eq:Z}
Z_{G,\alpha }(p):=\frac{1}{1-\alpha }\log _{G}\Big(\sum_{i=1}^{W}p_{i}^{%
\alpha }\Big).
\end{equation}%

From the identity $\sum_{i,j}(p_{i}q_{j})^{\alpha}=\sum_{i}p_{i}^{\alpha}\sum_{j}q_{j}^{\alpha}$, we deduce that every $Z$-entropy is composable, its composition law being $\Phi(x,y)=\frac{1}{1-\alpha}\,\chi\big((1-\alpha)x,(1-\alpha)y\big)$.

The function $G$ can be chosen so that the resulting $Z$-entropy fulfils the extensivity requirement in its strict form on a given universality class: this construction is recalled in Section \ref{sec:32} (Theorem \ref{theo1}).

\section{\texorpdfstring{The entropy $Z_{\alpha,\gamma}$: Construction and analytic properties}{The entropy Z: Construction and analytic properties}}
\label{sec:3}
In this section, we derive entropy \eqref{FE} and establish its main analytic and information-theoretical properties.
\subsection{On the Euler Gamma function and its inverse(s)}
\label{sec:31}
The Euler Gamma function $\Gamma(z)$ is a continuous function interpolating the factorial, $\Gamma(n+1)=n!$. A priori, there are infinitely many other possibilities, since infinitely many curves pass through any set of isolated points. However, we use the standard Gamma function, since its properties have been thoroughly investigated.

Moreover,  by the Bohr--Mollerup theorem \cite{Artin1964}, it is the unique logarithmically convex function $f$ on $(0,\infty)$ such that $f(1)=1$ and $f(x+1)=x\,f(x)$. As we shall see, logarithmic convexity is the property that ensures the concavity of entropy \eqref{FE} (Proposition \ref{prop:conc}).
On the positive real axis, the Gamma function $\Gamma(x)$ takes its minimum value at $x_0=1.46163\ldots$. The corresponding value is $\Gamma(x_0)=0.8856031944\ldots$.  For $x\geq x_0$ the restriction of the function $\Gamma(z)$ to the real axis is monotonically increasing, and can be inverted.
Following Uchiyama \cite{UPAMS2012}, the inverse of this function, defined on $[\Gamma(x_0),\infty)$, will be referred to as the \textit{principal inverse Gamma function}, and will be denoted by $\Gamma^{-1}(x)$.
Surprisingly, the inverse Gamma function has been the object of very few studies (see Refs. \cite{UPAMS2012,Pedersen2015,BCMONTH2018}).

The constant $\Gamma'(2)=\psi(2)=0.42278\ldots$ appearing in eq. \eqref{eq:FEcompact} is a value of the digamma function. Notice also that $\Gamma^{-1}(n!)=n+1$ for every integer $n\geq 1$.

An interesting approximation formula for the inverse Gamma function is \cite{BCMONTH2018}
\[
\Gamma^{-1}(x)\approx\frac{1}{2}+ \frac{c}{\mathcal{L}(c/e)}, \qquad c:=\ln \frac{x}{\sqrt{2\pi}},
\]
where $\mathcal{L}(x)$ denotes the principal branch of the real Lambert function \cite{Olver2010}.

\subsection{Mathematical derivation}
\label{sec:32}

We now derive the expression of the entropy \eqref{FE}, starting from the class of $Z$-entropies \eqref{eq:Z}, and imposing the extensivity requirement in its strict form. To this aim, we regard the growth function as a function $\mathcal{W}(x)$ of a real variable $x$, strictly increasing, hence invertible, on the range of interest; its inverse is denoted by $\mathcal{W}^{-1}$. Precisely, on the uniform distribution $p_i=1/W$ we have $Z_{G,\alpha}(1/W,\ldots,1/W)=G(\ln W^{1-\alpha})/(1-\alpha)$; we then impose the condition directly on the growth function, by requiring
\beq
\frac{G\big(\ln \mathcal{W}(N)^{1-\alpha}\big)}{1-\alpha} = \lambda N+ \mu,
\eeq
with $\lambda, \mu \in \mathbb{R}$. We obtain
\[
\mathcal{W}(N)=\exp \Big[\frac{1}{1-\alpha}\,G^{-1}\big((1-\alpha)\lambda N+ \Delta \big)\Big], \qquad \Delta:=(1-\alpha)\mu.
\]
Therefore, $G(t)= \lambda (1-\alpha)\,\mathcal{W}^{-1}\big(e^{t/(1-\alpha)}\big) + \Delta$,
and imposing $G(0)=0$, we obtain $\Delta= -\lambda(1-\alpha)\mathcal{W}^{-1}(1)$. Thus, we deduce the formula
\beq \label{eq:G}
G(t)= \lambda(1-\alpha) \Big[\mathcal{W}^{-1}\Big(e^{\frac{t}{1-\alpha}}\Big)-\mathcal{W}^{-1}(1)\Big].
\eeq
Finally, the condition $G(t)=t+O(t^{2})$, namely $G'(0)=1$, fixes the value of the constant: $\lambda=1/(\mathcal{W}^{-1})'(1)$. Substituting eq. \eqref{eq:G} into eq. \eqref{eq:Z}, we arrive at the following result.
\begin{theorem}[\cite{TJ2020SR}]
\label{theo1} Let $\mathcal{W}$ be the
state space growth rate function, corresponding to a given universality
class of a statistical system. Then there exists a group entropy which
satisfies the extensivity requirement in its strict form. This entropy is given by
\begin{equation}
Z_{\mathcal{W},\alpha }(p)=\lambda \left( \mathcal{W}^{-1}\left( \bigg(%
\sum_{i=1}^{W}p_{i}^{\alpha }\bigg)^{\frac{1}{1-\alpha }}\right) -\mathcal{W}%
^{-1}(1)\right) \ ,  \label{maineq}
\end{equation}%
where $\alpha >0$, $\lambda =\frac{1}{(\mathcal{W}^{-1})^{\prime }(1)}$, $%
p=(p_{1},...,p_{W})$ and it is assumed $(\mathcal{W}^{-1})^{\prime }(1)\neq
0 $.
\end{theorem}

For instance, for $\mathcal{W}(x)=x^{\gamma x}$ eq. \eqref{maineq} gives, up to a multiplicative constant, the entropy
\begin{equation}
Z^{\mathcal{L}}_{\alpha,\gamma }(p):=\exp \big[ \mathcal{L}\big( R_{\alpha}(p)/\gamma\big) \big] -1  \label{eq:lambert}
\end{equation}%
proposed in \cite{JPPT2018JPA}, which is equal to $N-1$ on the uniform distribution over $N^{\gamma N}$ states.

In the case of interest here, $\mathcal{W}(N)=(N!)^{\gamma}$, namely $\mathcal{W}(x)=\Gamma(x+1)^{\gamma}$, we have $\mathcal{W}^{-1}(s)=\Gamma^{-1}(s^{1/\gamma})-1$, so that $\mathcal{W}^{-1}(1)=1$ and $\lambda=\gamma/(\Gamma^{-1})'(1)=\gamma\,\Gamma'(2)$, and eq. \eqref{maineq} reduces to the expression \eqref{FE}.

\begin{remark} \label{rem:wp}
Entropy \eqref{FE} is well defined. Indeed, $R_{\alpha}(p)\geq 0$, so that the argument of $\Gamma^{-1}$ in eq. \eqref{eq:FEcompact} satisfies $e^{R_{\alpha}(p)/\gamma}\geq 1>\Gamma(x_0)$: it always belongs to the domain of the principal inverse, which is continuous and strictly increasing, with $\Gamma^{-1}(x)\geq 2$ for $x\geq 1$. Consequently, $Z_{\alpha,\gamma}(p)\geq 0$, and $Z_{\alpha,\gamma}(p)=0$ if and only if $p_i=1$ for some $i$. Moreover, $Z_{\alpha,\gamma}(p)$ is a continuous, strictly increasing function of $R_{\alpha}(p)$, hence it inherits the properties (SK1)-(SK3) from the R\'enyi entropy. Notice that the function $\mathcal{W}(x)=\Gamma(x+1)^{\gamma}$ is not monotone on $[0,1]$: it is strictly increasing for $x\geq x_0-1$, and this is the branch selected by the principal inverse.
\end{remark}

\begin{proposition} \label{prop:conc}
The entropy $Z_{\alpha,\gamma}$ \eqref{FE} is concave.
\end{proposition}
\begin{proof}
By eq. \eqref{eq:FEcompact}, $Z_{\alpha,\gamma}(p)=\lambda\,[h(R_{\alpha}(p)/\gamma)-2]$, where $h(s):=\Gamma^{-1}(e^{s})$ is the inverse of the restriction of $\ln\Gamma$ to $[2,\infty)$. Since this restriction is increasing and convex, $h$ is increasing and concave; the statement follows from the concavity of $R_{\alpha}$ for $0<\alpha\leq 1$.\footnote{The concavity of $R_{\alpha}$ is the reason for the restriction $0<\alpha\leq 1$ in Definition \ref{def:main}: for $\alpha>1$ the R\'enyi entropy is no longer concave, and this argument does not apply.}
\end{proof}

\subsection{Extensivity} By construction, the entropy \eqref{FE} satisfies the extensivity requirement in its strict form, which is crucial for possible information-theoretical and thermodynamic applications. This property can also be verified independently of the previous analysis.

\begin{proposition} \label{prop:ext}
Let $\mathcal{W}(N)= (N!)^\gamma$, with $N\geq 1$ integer. For the uniform distribution $p_i=1/W$, $i=1,\ldots,W$, we have
\beq \label{eq:exact}
Z_{\alpha,\gamma}\Big(\frac{1}{W},\ldots,\frac{1}{W}\Big) = \lambda\,(N-1), \qquad \lambda=\gamma\,\Gamma'(2),
\eeq
for all $0<\alpha\leq 1$ (see Remark \ref{rem:intpart} for the case in which $(N!)^{\gamma}$ is not an integer). Consequently, entropy \eqref{FE} satisfies the extensivity requirement in its strict form and, a fortiori, the asymptotic condition \eqref{eq:ext}, with $\ell=\lambda$.
\end{proposition}
\begin{proof}
Over the uniform distribution with $W$ states, $\sum_{i=1}^{W}p_i^{\alpha}=W^{1-\alpha}$, so that $R_{\alpha}(p)=\ln W$ and the argument of $\Gamma^{-1}$ in eq. \eqref{eq:FEcompact} is $W^{1/\gamma}$. For $W=(N!)^{\gamma}$ we obtain
\[
Z_{\alpha,\gamma}(p)= \lambda\,\big(\Gamma^{-1}(N!)- 2\big)=\lambda\,(N-1),
\]
where we took into account that $\Gamma^{-1}(N!)= N+1$.

If $(N!)^{\gamma}$ is not an integer, then $W=(N!)^{\gamma}-\delta$ with $0<\delta<1$. Let $h(s)=\Gamma^{-1}(e^{s})$ be the function introduced in the proof of Proposition \ref{prop:conc}, and let $s_{1}:=\ln W/\gamma$ and $s_{2}:=\ln N!$, so that $0\leq s_{1}<s_{2}$ and
\[
Z_{\alpha,\gamma}(p)=\lambda\,[h(s_{1})-2], \qquad \lambda\,(N-1)=\lambda\,[h(s_{2})-2].
\]
Since $\ln\Gamma(h(s))=s$, we have
\[
h'(s)=\frac{1}{\psi(h(s))}, \qquad \text{and therefore} \qquad 0<h'(s)\leq \frac{1}{\psi(2)},
\]
because $h(s)\geq 2$ and the digamma function $\psi=\Gamma'/\Gamma$ is increasing. By the mean value theorem, there exists $\xi\in(s_{1},s_{2})$ such that
\[
h(s_{2})-h(s_{1})=h'(\xi)\,(s_{2}-s_{1}), \qquad \text{hence} \qquad 0<h(s_{2})-h(s_{1})\leq \frac{s_{2}-s_{1}}{\psi(2)}.
\]
Multiplying by $\lambda=\gamma\,\psi(2)$, and observing that $\gamma\,(s_{2}-s_{1})=\ln \big((N!)^{\gamma}/W\big)$, we obtain
\[
0<\lambda\,(N-1)-Z_{\alpha,\gamma}(p)\leq \ln\frac{(N!)^{\gamma}}{W}=\ln\Big(1+\frac{\delta}{W}\Big)<\frac{1}{W}. \qedhere
\]
\end{proof}
\begin{remark} \label{rem:intpart}
In Proposition \ref{prop:ext}, $W=[(N!)^{\gamma}]$. Thus, eq. \eqref{eq:exact} is exact when $(N!)^{\gamma}$ is an integer, for instance when $\gamma$ is a positive integer; otherwise, as shown in the proof, it holds up to a correction $O(1/W)$. The same applies to Proposition \ref{prop:lambert} below.
\end{remark}
The extensivity property ensures that entropy \eqref{FE} is an appropriate measure of complexity for the universality class of systems exhibiting a factorial growth of their state space. In particular, it can be used as a permutation group entropy, according to the construction proposed in Refs. \cite{ADT2021CHA,ADT2022CNS,ADT2022CHA}. For a different recent approach to measures of statistical complexity, based on generalized informational functionals, see \cite{IP2026CNSNS,IPT2026JPA}.

\section{\texorpdfstring{Ordinal patterns and topological entropy}{Ordinal patterns and topological entropy}}
\label{sec:34}
\subsection{\texorpdfstring{Asymptotic and strict extensivity}{Asymptotic and strict extensivity}}
\label{sec:rate}
By Stirling's formula, $\ln N!=N\ln N-N+O(\ln N)$. Therefore, the growth laws $\mathcal{W}(N)=N^{\gamma N}$ and $\mathcal{W}(N)=(N!)^{\gamma}$ share the same leading behaviour, and one may expect the entropy \eqref{eq:lambert} to be extensive on the factorial class as well. This is indeed the case, in agreement with \cite{ADT2021CHA}, but in the asymptotic sense \eqref{eq:ext} only, and with a slow rate of convergence.
\begin{proposition} \label{prop:lambert}
Let $\mathcal{W}(N)= (N!)^\gamma$, with $N\geq 2$ integer. On the uniform distribution over $W$ states, the entropy \eqref{eq:lambert} takes the value $u_N-1$, where $u_N>1$ is the unique solution of the equation $u\ln u=\ln N!$. Moreover, $N(1-1/\ln N)<u_N<N$
and, for $N\to\infty$,
\beq \label{eq:slow}
\frac{u_N-1}{N}=1-\frac{1}{1+\ln N}+O\Big(\frac{1}{\ln^{3}N}\Big).
\eeq
\end{proposition}
\begin{proof}
On the uniform distribution, $R_{\alpha}(p)=\gamma\ln N!$, so that the entropy \eqref{eq:lambert} equals $u_N-1$, with $u_N:=\exp[\mathcal{L}(\ln N!)]$. Since $\mathcal{L}(x)e^{\mathcal{L}(x)}=x$, we have
\[
u_N\ln u_N=\ln N!\,;
\]
the solution of this equation is unique, since the function $u\ln u$ is strictly increasing for $u\geq 1$.
The upper bound $u_N<N$ follows from $\ln N!<N\ln N$. Concerning the lower bound, let $v:=N(1-1/\ln N)$. If $v\leq 1$ there is nothing to prove; otherwise, by the elementary inequality $N!\geq (N/e)^{N}$, we have
\[
v\ln v<v\ln N=N\ln N-N\leq \ln N!\,,
\]
hence $v<u_N$.
Finally, let us write $u_N=N(1-\epsilon_N)$, with $0<\epsilon_N<1/\ln N$. Since $\ln N!=N\ln N-N+O(\ln N)$ by Stirling's formula, the equation $u_N\ln u_N=\ln N!$, divided by $N$, reads
\[
\epsilon_N\ln N-(1-\epsilon_N)\ln (1-\epsilon_N)=1+O\Big(\frac{\ln N}{N}\Big).
\]
Since $-(1-\epsilon)\ln(1-\epsilon)=\epsilon+O(\epsilon^{2})$ and $\epsilon_N<1/\ln N$, we get
\[
\epsilon_N\,(1+\ln N)=1+O\big(\ln^{-2}N\big), \qquad \text{namely} \qquad \epsilon_N=\frac{1}{1+\ln N}+O\big(\ln^{-3}N\big).
\]
As $(u_N-1)/N=1-\epsilon_N-1/N$, eq. \eqref{eq:slow} follows.
\end{proof}
Thus, on the factorial class the relative deviation of the entropy \eqref{eq:lambert} from its limiting value decays as $1/\ln N$ only. By contrast, for the entropy \eqref{FE} we have $Z_{\alpha,\gamma}/(\lambda N)=1-1/N$ by Proposition \ref{prop:ext}; the term $-1/N$, common to both entropies, is due to the fact that they vanish for $N=1$. The two behaviours, which do not depend on $\alpha$ and $\gamma$, are compared in Table \ref{tab:1}.

\begin{table}[h]
\caption{Entropies \eqref{eq:lambert} and \eqref{FE} on the uniform distribution over $(N!)^{\gamma}$ states, divided by their asymptotic values $N$ and $\lambda N$, respectively.}\label{tab:1}
\centering
\smallskip
\begin{tabular}{lcccccccc}
\hline
$N$ & $3$ & $5$ & $7$ & $10$ & $20$ & $10^{2}$ & $10^{3}$ & $10^{6}$ \\
\hline
$(u_N-1)/N$ & 0.411 & 0.535 & 0.597 & 0.650 & 0.723 & 0.814 & 0.872 & 0.932 \\
$Z_{\alpha,\gamma}/(\lambda N)$ & 0.667 & 0.800 & 0.857 & 0.900 & 0.950 & 0.990 & 0.999 & 1.000 \\
\hline
\end{tabular}
\end{table}

Conversely, on the class $\mathcal{W}(N)=N^{\gamma N}$ the entropy \eqref{eq:lambert} is, by construction, strictly extensive, whereas $Z_{\alpha,\gamma}$ is extensive in the asymptotic sense only: by Stirling's formula, $Z_{\alpha,\gamma}/(\lambda N)=1+1/\ln N+O(\ln^{-3}N)$. Thus, the strict form of the extensivity requirement distinguishes the two classes, whereas condition \eqref{eq:ext} does not.

\subsection{\texorpdfstring{Ordinal patterns}{Ordinal patterns}}
\label{sec:ordinal}
The previous comparison is relevant in the analysis of ordinal patterns. Let $(x_t)_{t\geq 1}$ be a real-valued stationary process and let $L\geq 2$ be an integer. As recalled in the Introduction, each window $(x_t,\ldots,x_{t+L-1})$ is replaced by its ordinal pattern, namely the permutation of $\{1,\ldots,L\}$ that sorts it, and one considers the probability distribution $p=(p_{\pi})$ of the $L!$ possible patterns. In the notation of this paper, the pattern length plays the role of the number of constituents, $N=L$, and the number of states is $W=L!$: this is the factorial class with $\gamma=1$.

If the $x_t$ are independent, identically distributed random variables with a continuous distribution (white noise), ties occur with zero probability and, by symmetry, all the orderings of a window are equally likely: $p_{\pi}=1/L!$ for every pattern $\pi$. Hence, $p$ is the uniform distribution over $L!$ states. The permutation entropy \cite{Bandt2002}, namely the Shannon entropy of $p$, is equal to $\ln L!$, and its value per symbol, $\ln L!/L\sim \ln L$, diverges. By Proposition \ref{prop:ext}, instead,
\[
Z_{\alpha,1}(p)=\Gamma'(2)\,(L-1)
\]
for every $L$: the entropy \eqref{FE} is exactly linear in the pattern length, and its value per symbol converges to $\Gamma'(2)$.

This is relevant since only short patterns are accessible in practice: a reliable estimate of the probabilities $p_{\pi}$ requires a number of data much larger than $L!$, and the values $3\leq L\leq 7$ are typically used \cite{Bandt2002}. In this range, the entropy \eqref{eq:lambert} is still far from its asymptotic behaviour: by Table \ref{tab:1}, its value divided by $L$ lies between $0.41$ and $0.60$.

\begin{remark} \label{rem:gamma}
The parameter $\gamma$ arises naturally in the multivariate case. Consider a time series with $d$ components, each encoded through its ordinal patterns of length $L$: there are $(L!)^{d}$ joint patterns, all equiprobable when the components are independent white noise processes. This is the class $\mathcal{W}(L)=(L!)^{\gamma}$ with $\gamma=d$, and by Proposition \ref{prop:ext} the entropy \eqref{FE} is again exactly linear in $L$, namely $Z_{\alpha,d}=d\,\Gamma'(2)\,(L-1)$.
\end{remark}

\subsection{\texorpdfstring{A topological version of the entropy $Z_{\alpha,\gamma}$}{A topological version of the entropy Z}}
\label{sec:top}
For a general stationary process, not all the ordinal patterns need to occur. As in Remark \ref{rem:gamma}, we consider a time series with $\gamma$ components, so that there are $(L!)^{\gamma}$ possible patterns of length $L$; scalar time series correspond to $\gamma=1$. Let $A_L$, with $1\leq A_L\leq (L!)^{\gamma}$, denote the number of its \textit{allowed} patterns of length $L$, namely those with $p_{\pi}>0$.

\begin{definition} \label{def:top}
The \textit{topological entropy} of order $L$ associated with the entropy \eqref{FE} is
\[
Z^{\mathrm{top}}(L):=\lambda\,\big[\Gamma^{-1}\big(A_L^{1/\gamma}\big)-2\big],
\]
namely the value of $Z_{\alpha,\gamma}$ on the uniform distribution over the allowed patterns.
\end{definition}
The name is motivated by the analogy with the topological permutation entropy, which depends only on the number of allowed patterns \cite{Bandt2002B}. Notice that
\[
L_{\mathrm{eff}}:=\Gamma^{-1}\big(A_L^{1/\gamma}\big)-1
\]
satisfies $\Gamma(L_{\mathrm{eff}}+1)^{\gamma}=A_L$: it can be regarded as an effective length, for which the unconstrained patterns are as many as the allowed patterns of length $L$.

\begin{proposition} \label{prop:top}
Let $p$ be the distribution of the ordinal patterns of length $L$ of a given process. Then:
\begin{enumerate}
\item[(i)] $Z_{\alpha,\gamma}(p)\leq Z^{\mathrm{top}}(L)$ for all $0<\alpha\leq 1$, with equality if and only if the allowed patterns are equiprobable.
\item[(ii)] $0\leq Z^{\mathrm{top}}(L)\leq \lambda\,(L-1)$, and the upper bound is attained if and only if all the patterns are allowed, as for white noise.
\item[(iii)] If $\ln A_L/(\gamma\ln L!)\to c$ for $L\to\infty$, then $Z^{\mathrm{top}}(L)/L\to c\,\lambda$. In particular, $Z^{\mathrm{top}}(L)/L\to 0$ whenever $A_L$ grows at most exponentially with $L$.
\end{enumerate}
\end{proposition}
\begin{proof}
(i) For $0<\alpha\leq 1$ we have $R_{\alpha}(p)\leq \ln A_L$, with equality if and only if $p$ is uniform on its support; the statement follows, since $Z_{\alpha,\gamma}(p)$ is a strictly increasing function of $R_{\alpha}(p)$ (Remark \ref{rem:wp}).

(ii) It is a consequence of the inequalities $1\leq A_L^{1/\gamma}\leq L!$, since $\Gamma^{-1}$ is strictly increasing, $\Gamma^{-1}(1)=2$ and $\Gamma^{-1}(L!)=L+1$.

(iii) Let $x_L:=\Gamma^{-1}(A_L^{1/\gamma})$, so that $\ln\Gamma(x_L)=\ln A_L/\gamma$. By Stirling's formula, $\ln \Gamma(x)\sim x\ln x$ for $x\to\infty$. Hence, if $c>0$, we get $x_L\ln x_L\sim c\,L\ln L$, so that $\ln x_L\sim \ln L$ and $x_L\sim c\,L$.

If $c=0$, let $\varepsilon>0$. For $L$ large enough, $\ln A_L\leq \varepsilon\,\gamma\ln L!$, namely $A_L^{1/\gamma}\leq (L!)^{\varepsilon}$; since $\Gamma^{-1}$ is increasing, we have
\[
2\leq x_L\leq \Gamma^{-1}\big((L!)^{\varepsilon}\big).
\]
By the previous case, with $(L!)^{\varepsilon\gamma}$ in place of $A_L$, the right-hand side divided by $L$ tends to $\varepsilon$. Since $\varepsilon$ is arbitrary, $x_L/L\to 0$.
\end{proof}
For scalar time series generated by piecewise monotone interval maps, the number of allowed patterns grows at most exponentially with $L$ \cite{Bandt2002B}. Thus, by (i) and (iii) with $\gamma=1$, the value per symbol of the entropy \eqref{FE} tends to zero for these deterministic signals and to $\Gamma'(2)$ for white noise, whereas that of the permutation entropy is finite in the first case and diverges in the second. For a review of the ordinal methods used to distinguish deterministic chaos from noise, see \cite{ZO2021CP}.

\section{\texorpdfstring{The group-theoretical structure associated with $Z_{\alpha,\gamma}$}{The group-theoretical structure associated with Z}}
\label{sec:5}
Let $p^{A}=\{p_{i}^{A}\}_{i=1}^{W_{A}}$ and $p^{B}=\{p_{j}^{B}\}_{j=1}^{W_{B}}$ be two sets of probabilities associated with two statistically independent systems $A$ and $B$. By construction, the following important property holds.

\begin{proposition} \label{prop:comp}
The entropy $Z_{\alpha,\gamma}$ \eqref{FE} is strictly composable, namely
\[
Z_{\alpha,\gamma}(A\times B)= \Phi\big(Z_{\alpha,\gamma}(A), Z_{\alpha,\gamma}(B)\big)
\]
for all statistically independent systems $A$ and $B$, where the associated group law $\Phi(x,y)$ can be written in terms of the Gamma function as
\beq \label{eq:Gammaphi}
\Phi(x,y)= \lambda \left\{\Gamma^{-1}\Big[
\Gamma\left(\frac{x}{\lambda}+2\right) \Gamma\left(\frac{y}{\lambda}+2\right)
\Big] -2\right\} \ ,
\eeq
for $x,y\geq 0$, with $\lambda =\gamma\, \Gamma'(2)$.
\end{proposition}
\begin{proof}
By eq. \eqref{eq:FEcompact}, $\Gamma\big(Z_{\alpha,\gamma}(p)/\lambda+2\big)=e^{R_{\alpha}(p)/\gamma}$ for every $p\in\mathcal{P}$. Since the R\'enyi entropy is additive, $R_{\alpha}(p^{A}\times p^{B})=R_{\alpha}(p^{A})+R_{\alpha}(p^{B})$, we deduce
\[
\Gamma\Big(\frac{Z_{\alpha,\gamma}(A\times B)}{\lambda}+2\Big)=\Gamma\Big(\frac{Z_{\alpha,\gamma}(A)}{\lambda}+2\Big)\,\Gamma\Big(\frac{Z_{\alpha,\gamma}(B)}{\lambda}+2\Big).
\]
The right-hand side is not smaller than $1$; therefore, we can apply the principal inverse $\Gamma^{-1}$ to both sides, which gives eq. \eqref{eq:Gammaphi}. Equivalently, eq. \eqref{eq:Gammaphi} is obtained by substituting eq. \eqref{eq:G}, with $\mathcal{W}(x)=\Gamma(x+1)^{\gamma}$, into the composition law of the $Z$-entropies (Section \ref{sec:23}). Finally, we can write $\Phi(x,y)=F^{-1}(F(x)+F(y))$, where $F(x):=\gamma\ln \Gamma(x/\lambda+2)$ is strictly increasing for $x\geq 0$ and $F(0)=0$; properties (C2)-(C4) follow immediately.
\end{proof}

The group law \eqref{eq:Gammaphi} can be expanded explicitly: its coefficients involve the values $\zeta(k)$ of the Riemann zeta function at the integers $k\geq 2$ (for other relations between formal group laws and zeta functions, see \cite{PT2015TAMS}).
\begin{proposition} \label{prop:fgl}
The function $\Phi(x,y)$ \eqref{eq:Gammaphi} is real-analytic in a neighbourhood of the origin, and its Taylor series is a commutative one-dimensional formal group law over $\mathbb{R}$. Its logarithm in the sense of formal group theory \cite{Haze}, namely the series $F(x)=x+O(x^{2})$ such that $F(\Phi(x,y))=F(x)+F(y)$, is
\beq \label{eq:Flog}
F(x)=\gamma\ln\Gamma\Big(2+\frac{x}{\lambda}\Big)=x+\gamma\sum_{k=2}^{\infty}\frac{(-1)^{k}\,(\zeta(k)-1)}{k}\,\Big(\frac{x}{\lambda}\Big)^{k},\qquad |x|<2\lambda.
\eeq
Consequently,
\beq \label{eq:Phiseries}
\Phi(x,y)=x+y+a\,xy+b\,\big(x^{2}y+xy^{2}\big)+c\,\big(x^{3}y+xy^{3}\big)+d\,x^{2}y^{2}+\ldots,
\eeq
where
\begin{align*}
a&=-\frac{1}{\gamma}\,\frac{\zeta(2)-1}{\Gamma'(2)^{2}},\qquad b=\frac{1}{\gamma^{2}}\left[\frac{\zeta(3)-1}{\Gamma'(2)^{3}}+\frac{(\zeta(2)-1)^{2}}{\Gamma'(2)^{4}}\right],\\
c&=-\frac{1}{\gamma^{3}}\left[\frac{\zeta(4)-1}{\Gamma'(2)^{4}}+\frac{2\,(\zeta(2)-1)(\zeta(3)-1)}{\Gamma'(2)^{5}}+\frac{(\zeta(2)-1)^{3}}{\Gamma'(2)^{6}}\right],\\
d&=-\frac{1}{\gamma^{3}}\left[\frac{3\,(\zeta(4)-1)}{2\,\Gamma'(2)^{4}}+\frac{4\,(\zeta(2)-1)(\zeta(3)-1)}{\Gamma'(2)^{5}}+\frac{5\,(\zeta(2)-1)^{3}}{2\,\Gamma'(2)^{6}}\right],
\end{align*}
and the dots stand for terms of degree at least five.
\end{proposition}
\begin{proof}
The function $\Gamma(2+z)$ is analytic and has no zeros in the disc $|z|<2$; hence, $F$ is analytic for $|x|<2\lambda$, with $F(0)=0$ and $F'(0)=\gamma\,\Gamma'(2)/\lambda=1$. Therefore, $F$ admits an analytic inverse in a neighbourhood of the origin, and the relation $\Phi(x,y)=F^{-1}(F(x)+F(y))$ shows that $\Phi$ is analytic near the origin and that its Taylor series satisfies conditions (i) and (ii) of Definition \ref{def:fgl}, as well as the commutativity condition. The expansion \eqref{eq:Flog} follows from the classical series \cite[Eq. 5.7.3]{Olver2010}
\[
\ln\Gamma(1+z)=-\ln(1+z)+\Gamma'(2)\,z+\sum_{k=2}^{\infty}\frac{(-1)^{k}\,(\zeta(k)-1)}{k}\,z^{k},\qquad |z|<2,
\]
and from the identity $\Gamma(2+z)=(1+z)\,\Gamma(1+z)$. Finally, if $F(x)=x+\sum_{k\geq 2}f_{k}x^{k}$, a direct computation gives
\begin{align*}
F^{-1}(F(x)+F(y))={}&x+y-2f_{2}\,xy+(4f_{2}^{2}-3f_{3})\,(x^{2}y+xy^{2})\\
&-4\,(2f_{2}^{3}-3f_{2}f_{3}+f_{4})\,(x^{3}y+xy^{3})\\
&-2\,(10f_{2}^{3}-12f_{2}f_{3}+3f_{4})\,x^{2}y^{2}+\ldots,
\end{align*}
namely eq. \eqref{eq:Phiseries}, since by eq. \eqref{eq:Flog} and $\lambda=\gamma\,\Gamma'(2)$ we have
\[
f_{k}=\frac{(-1)^{k}\,(\zeta(k)-1)}{k\,\gamma^{k-1}\,\Gamma'(2)^{k}}, \qquad k\geq 2. \qedhere
\]
\end{proof}
More generally, the coefficients of the terms of degree $n$ in eq. \eqref{eq:Phiseries} are proportional to $\gamma^{1-n}$. Thus, for $\gamma\to\infty$ the group law \eqref{eq:Gammaphi} reduces to the additive one, in agreement with the following result.

\begin{proposition} \label{prop:limit}
For every $p\in\mathcal{P}$, the following property holds:
\beq
\lim_{\gamma\to \infty} Z_{\alpha, \gamma}(p)= R_{\alpha}(p).
\eeq
 In particular,
\beq
\lim_{\gamma\to \infty,\, \alpha\to 1} Z_{\alpha, \gamma}(p)= \sum_{i=1}^{W} p_i \ln \frac{1}{p_i}.
\eeq
\end{proposition}
\begin{proof}
Since $(\Gamma^{-1})'(1)=1/\Gamma'(2)$, for $\gamma\to\infty$ we have $\Gamma^{-1}(e^{R/\gamma})=2+R/(\gamma\,\Gamma'(2))+O(\gamma^{-2})$, uniformly for $R$ in bounded sets. Multiplying by $\lambda=\gamma\,\Gamma'(2)$, eq. \eqref{eq:FEcompact} gives the first statement; the second one follows, since $R_{\alpha}(p)\to R_{1}(p)$ for $\alpha\to 1$.
\end{proof}

\vspace{2mm}

\begin{remark} \label{rem:SJ}
The entropy $Z_{\alpha,\gamma}$ is also compatible with the Shore--Johnson axioms of statistical inference, in the sense of \cite{JK2019PRL}: there, the maximum entropy procedure is shown to satisfy these axioms if and only if the maximized functional has the form $f\big((\sum_{i} p_i^{q})^{1/(1-q)}\big)$, with $q>0$ and $f$ strictly increasing, and entropy \eqref{FE} has this form, with $q=\alpha$ and $f(x)=\lambda\,[\Gamma^{-1}(x^{1/\gamma})-2]$. This paves the way to applications of entropy \eqref{FE} in statistical mechanics, in complexity science \cite{ADT2021CHA,ADT2022CNS,ADT2022CHA} as a proper information measure for systems with a rapidly growing state space, and in thermodynamics \cite{JJT2026ROPP}.
\end{remark}
The study of these applications will be the object of future investigations.

\section*{Acknowledgments}

The research of P. T. has been supported by the Project PID2024-156610NB-I00 of Ministerio de Ciencia, Innovaci\'on y Universidades, and by the Severo Ochoa Programme for Centres of Excellence in R\&D
(CEX2023-001347-S), Ministerio de Ciencia, Innovaci\'{o}n y Universidades y Agencia Estatal de Investigaci\'on, Spain.  P. T. is a member of the Gruppo Nazionale di Fisica Matematica (GNFM) of the Istituto Nazionale di Alta Matematica (INdAM).

\end{document}